\documentclass[runningheads]{llncs}

\usepackage[T1]{fontenc}
\usepackage{newtxtext}
\usepackage[varvw]{newtxmath}
\usepackage{graphicx}
\usepackage{booktabs}
\usepackage{url}
\usepackage{color}

\usepackage[hidelinks]{hyperref}

\graphicspath{{figs/}}

\newif\ifanon
\anonfalse

\begin{document}

\title{CipherFlute: Embedding Secrets in Everyday Objects with 3D-Printed Whistles That Can Be Decoded Without Special Equipment}
\titlerunning{CipherFlute}

\ifanon
  \author{Anonymous Author(s)}
  \authorrunning{Anonymous}
  \institute{Anonymous Institution}
\else
  \author{Kazutaka Kurihara\orcidID{0000-0003-3980-9774}}
  \authorrunning{K. Kurihara}
  \institute{Tsuda University, 2-1-1 Tsuda-machi, Kodaira, Tokyo 187-8577, Japan\\
  \email{kurihara@tsuda.ac.jp}}
\fi

\maketitle

\begin{abstract}
From PINs to recovery passphrases for cryptocurrency wallets, there is a demand for keeping secret information offline, in physical form, as a supplementary means for emergencies.
This paper proposes CipherFlute, a method that encodes secret information into the tube lengths of multiple whistles embedded in a 3D-printed everyday object and reads it out from the pitches produced when the whistles are blown.
Because the code is expressed as shape, the material and color of the storage medium are largely unconstrained, and a wide range of filaments for common FDM 3D printers can be used.
The embedded whistle unit can be printed without support material over a 270-degree range of orientations, from $-135$ to $+135$ degrees about its long axis when laid flat, so it can be placed to suit the shapes of various everyday objects.
We release as a toolkit the CAD data of the whistle unit, the encoding and decoding code, procedural information for decoding without any electronic device, and a skill for large language model agents that embeds whistles into everyday objects.
Using the toolkit, we present examples designed by an AI: embeddings into a card, a box, a bookend, a 3D-printer filament spool, and image tiles made by dividing a picture into a grid.

\end{abstract}

\section{Introduction}
\label{sec:intro}

With the spread of cryptocurrency wallets and digital signatures, how to keep, in some physical form, the recovery value that becomes the last resort when both passwords and devices are lost has become a practical problem, and products that stamp such values on metal plates~\cite{metalseed} have become established.
Everyday life, meanwhile, is full of smaller items that one would like to handle more casually, such as PINs and passphrases.
In this paper we collectively call the values to be kept in this way \emph{secret information}, or simply \emph{secrets}.

In designing such a storage medium, where the secret is hidden and what is needed to read it out are important.
Besides a simple mechanism for reading the secret, providing a mechanism that allows readout by the simplest possible means, in preparation for emergencies, is one aspect of the medium's functionality.

Existing media also share a common constraint.
Both word lists written on paper and two-dimensional codes engraved on metal or resin plates~\cite{seedqr,qrsafeshare} assume that the code is visible on the surface, so in order to prevent the code from being read from the appearance, the medium itself basically has to be hidden.

\begin{figure}[tb]
\centering
\includegraphics[width=0.55\textwidth]{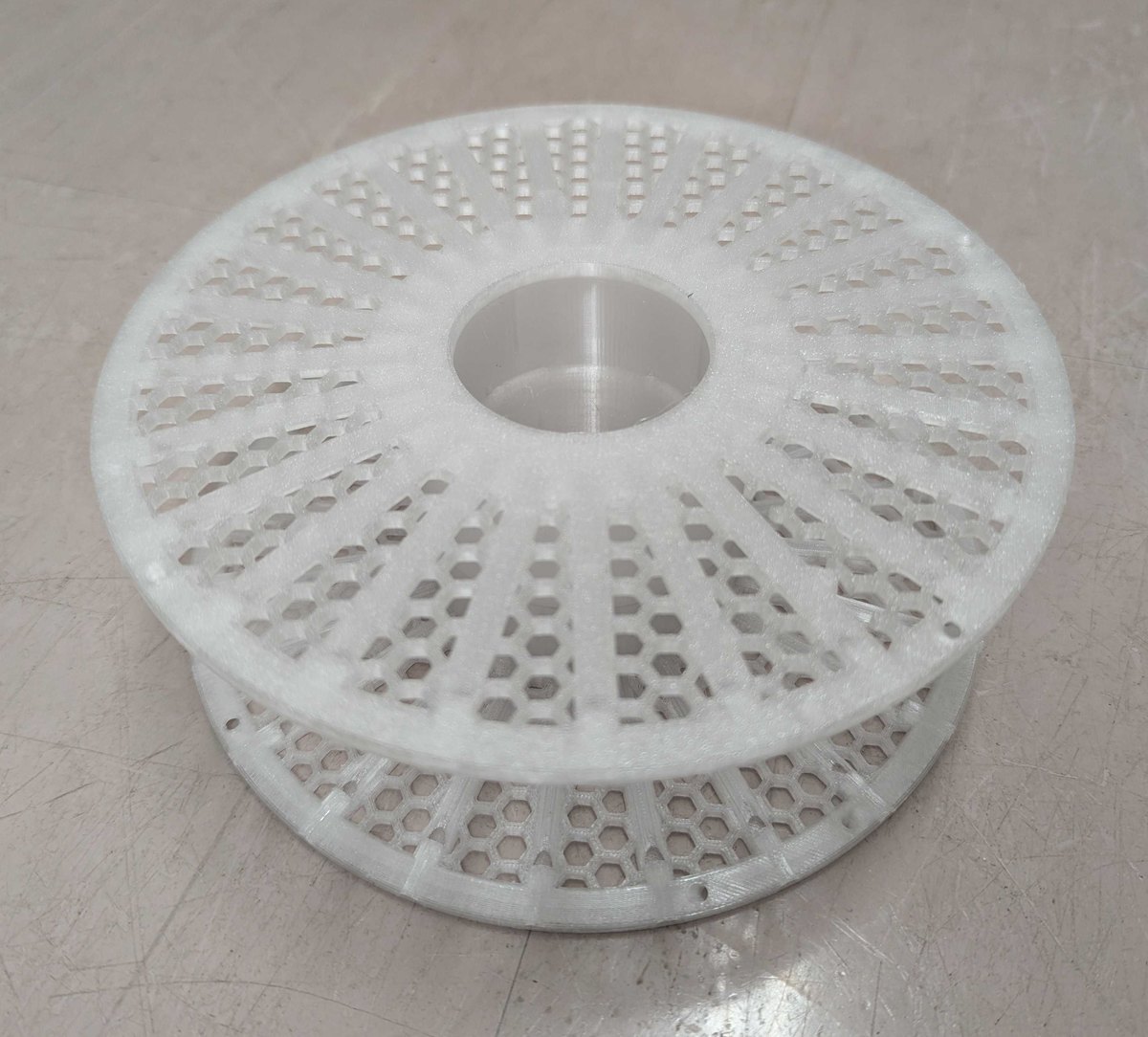}
\caption{An example of a 3D-printer filament spool that holds 128 bits of secret information with an error-correcting code using CipherFlute. The whistles embedded in an object that looks like an everyday item are blown, and the secret is extracted from the pitches.}
\label{fig:overview}
\end{figure}

In this study we propose CipherFlute, a method that encodes a secret into multiple 3D-printed whistles and reads out the pitches produced by blowing them (Fig.~\ref{fig:overview}).
Since the length of the tube determines the pitch, the code is expressed as shape.
A resonant tube can exist as an internal cavity of an object; all that is needed on the outside are two small openings, the mouthpiece into which breath is blown and the ``window'' that radiates the sound.

The contributions of this study are the following four.

First, we present a storage medium that can be disguised as an everyday object and yet can be read by a person without electronic devices.
Because the pitch slots are spaced in semitones, any equal-tempered keyboard instrument serves directly as a lookup table for pitch.
All that is required is to judge whether two tones have the same pitch.
If the two tones differ, beats are heard; if they match, the beats vanish, so whether the two tones have the same pitch can be judged by ear.
If a plate on which the whistles corresponding to the 12 slots are arranged (hereafter, the \emph{comparison plate}) is printed in advance, no external instrument is needed either, and readout is completed with 3D-printed objects alone.
Within the scope of our survey, we found no storage medium that satisfies both disguise as an everyday object and readout without electronic devices.

Second, by encoding with whistle pitches spaced in semitones, we present a method by which a passive acoustic storage medium can read out a value that is unknown to the reader side.
In prior work in which passive acoustic parts are blown or plucked to be read, the list of candidates to be identified is known to the decoder.

Third, we present a storage medium that can embed secrets in diverse everyday objects.
Because the code is expressed as shape, the material and color of the medium are free, and it can be printed with many consumer filaments.
Furthermore, it can be printed without support material, and the usable orientations span a 270-degree range from $-135$ to $+135$ degrees.
The orientation can therefore be chosen to fit the shape of the host object.

Fourth, as a passive acoustic storage medium whose data length can be chosen freely, we succeeded in encoding and decoding up to 186.8 bits, including 128 bits, the size commonly used for cryptocurrency passphrases.
The effective data capacity of the prior example equipped with error correction~\cite{acousticbarcodes} is 12 bits.

Note that, because the method uses the well-known pitches of equal temperament as its code, it is vulnerable to eavesdropping on, or recording of, the sound emitted during decoding.
Nevertheless, keeping a secret redundantly by multiple means has value, and we assume that decoding is performed not daily but roughly once, in an emergency.

\section{Related Work}
\label{sec:related}

Research that embeds information inside objects or in the by-products of fabrication and reads it out with dedicated equipment has accumulated for more than a decade since InfraStructs~\cite{infrastructs} (Table~\ref{tab:compare}).
InfraredTags~\cite{infraredtags} embeds a two-dimensional code inside a filament that transmits infrared light and reads it with a near-infrared camera, and AirCode~\cite{aircode} reads air pockets just below the surface by projecting known optical patterns, recording about 500 bits.
Both strongly constrain the material of the storage medium.
The former requires the whole object to be printed with a specific black infrared-transmitting filament and leaves other colors as future work.
The latter requires a homogeneous, translucent material, and the paper itself acknowledges that FDM printing does not yield homogeneity and that opaque paint causes failure.
In other words, the host object is constrained by material.
Our method expresses the code as shape, so it can be printed with many consumer filaments, and a whistle-shaped recess (pocket) can be carved into the design of an existing everyday object to embed the whistles afterwards.
InfoPrint~\cite{infoprint}, the series of studies by Uehira et al.~\cite{uehira}, identification by acoustic response~\cite{kubo}, and embedding into food~\cite{miyatake} likewise require dedicated facilities.

Among unpowered objects that are read by sound, Acoustic Barcodes~\cite{acousticbarcodes} demonstrated 12 bits after error correction, followed by Acoustic Voxels~\cite{acousticvoxels}, Blowhole~\cite{blowhole}, and SoundOff~\cite{soundoff}.
Our work shares its operating principle with prior work that reads passive acoustic parts by blowing or plucking them, such as FluteCase~\cite{whoosh} and Lamello~\cite{lamello}, and also shares the point that information is recorded in shape.
However, what is recorded there is an identifier that points to a position or a command; it is fixed at the design time of the part, identical across all copies, and its mapping is known to the decoder.
In our work, what is recorded is the value itself to be conveyed; it differs from one individual object to another and becomes known only by measurement.
Because the decoder estimates the pitch and quantizes it onto a grid, it can read out an unknown value.
This difference is also reflected in capacity: an identifier needs only as many candidates as there are choices, whereas our method records, for example, 128 bits with 49 whistles.
Normalization by a reference tone and a discussion of handling secret information were found in none of the studies we surveyed.

The process of computing a printable whistle shape and tuning it to a target pitch is an established technique~\cite{printone,openwind}, and the design of the whistle itself carries no novelty in this study.
Printone~\cite{printone} treats the variability of pitch caused by blowing as an advantage, whereas in our work the same variability causes misreading, so we treat it as noise to be cancelled; this is where the two differ.

The encoding used in this study also resembles communication schemes that assign symbols to several discrete frequencies to send data by sound, and their later implementations~\cite{schenker,itutq23,ggwave}, but the transmitting side differs.
In communication, the transmitter can generate an arbitrary signal on the spot, whereas in our method the shape of the object itself fixes and holds the signal.
What we value is not the speed of the channel but maintaining the same signal for a long time without power.

For the physical keeping of secrets, engraving on metal plates~\cite{metalseed} is used, and specifications for two-dimensional codes~\cite{seedqr} and tools~\cite{qrsafeshare} have been published, but all of them presuppose that the code is visible in order to be read, so the medium itself must separately be hidden.

The configuration of adding an error-correcting code to an unpowered medium and decoding it by hand alone has a precedent in codex32~\cite{codex32,codex32impl}, which is more thoroughgoing than our work in requiring no electronic device whatsoever, but its storage medium is a printed character string and it does not deal with disguise as an everyday object.
The approach that mixes DNA into the material~\cite{dnaofthings} can embed 1.4~MB into the lens of reading glasses without power, but readout requires the destructive operation of cutting out the object and a device that reads DNA base sequences (a DNA sequencer).
Visual cryptography~\cite{visualcrypto} and card-based cryptography~\cite{cardbased} are also schemes that a human can decode without a computing device, but the code or the tools appear in the outward form and the existence of the secret cannot be concealed, which they have in common with codex32.
The position of this study, that the power to protect the secret rests on secret sharing alone, was published earlier by QR SafeShare~\cite{qrsafeshare}.

Table~\ref{tab:compare} lists the demonstrated capacity and the equipment required for readout, using the values in the primary sources.
Both in density per area and in speed, our method falls below optical codes (at credit-card size, 51 bits for AnisoTag~\cite{anisotag} versus 20.8 bits for ours).
What we demonstrated is the capacity that can be reached while keeping the conditions that the object is not disassembled, no specialized facility is used, and the owner can read it on the spot, repeatedly.
Passive acoustic tags satisfy these conditions, but the prior examples demonstrated at most 12 bits after error correction, and objects mixed with DNA have enormous capacity but destructive readout.

\begin{table}[tb]
\caption{Comparison with prior work. Demonstrated capacities follow the original papers: AirCode at 5\,cm square, Acoustic Barcodes after error correction, Lamello with four comb teeth, Blowhole with six holes, and SoundOff with 15 tags. FluteCase has no notion of information amount. For this study, the values are given per object, in three rows (Sect.~\ref{sec:objects}).}
\label{tab:compare}
\centering
\footnotesize
\begin{tabular}{@{}lllr@{\hspace{2pt}}l@{}}
\toprule
Study & Reader & Action & Capacity & Error correction \\
\midrule
InfraStructs~\cite{infrastructs} & terahertz imaging & passive & 27\,bit & none \\
AirCode~\cite{aircode} & projector and camera & passive & $\approx$500\,bit & Reed--Solomon \\
LayerCode~\cite{layercode} & camera & passive & 24\,bit & none (stated) \\
InfraredTags~\cite{infraredtags} & near-infrared module & passive & $\approx$83\,bit & per standard \\
StructCode~\cite{structcode} & camera & passive & up to 228\,bit & none \\
Acoustic Barcodes~\cite{acousticbarcodes} & contact microphone & swipe & 12\,bit & ext. Golay etc. \\
Lamello~\cite{lamello} & contact microphone & pluck & $\approx$2\,bit & none \\
Acoustic Voxels~\cite{acousticvoxels} & smartphone & white noise & 4\,bit & none \\
FluteCase~\cite{whoosh} & smartwatch & blow & --- & --- \\
Blowhole~\cite{blowhole} & microphone & blow & $\approx$2.6\,bit & none \\
SoundOff~\cite{soundoff} & ultrasonic microphone & passive & $\approx$3.9\,bit & none \\
codex32~\cite{codex32,codex32impl} & none (pen, paper) & read & 128\,bit & BCH \\
\midrule
This study, card (8 whistles) & none (instrument) & blow & 20.8\,bit & Reed--Solomon \\
This study, spool (49 whistles) & none (instrument) & blow & 128\,bit & Reed--Solomon \\
This study, 9 tiles (81 whistles) & none (instrument) & blow & 186.8\,bit & Reed--Solomon \\
\bottomrule
\end{tabular}
\end{table}

\section{Design and Implementation of CipherFlute}
\label{sec:design}

\subsection{Sound-Producing Unit}
\label{sec:tube}

The sound-producing unit is a fipple whistle whose cross-section is a small cylinder bisected along its axis (thickness 4\,mm, width 7\,mm).
This whistle can be printed lying flat on a consumer 3D printer without support material, and several of them can be fused side by side.
The outer shape is identical for all whistles; an internal partition wall sets the tube length according to the pitch.
For reproducible fabrication and stable sound production, the wall is 1.0\,mm thick and the window is cut deep.
The mouthpiece is 7\,mm wide, the same as the whistle.
When the mouth slides across adjacent whistles, a transient in which two whistles sound at once can occur, but an interval in which each whistle sounds alone can be secured by the way the mouth is moved, and the judgment is made in that interval.

The relationship between the tube length $L$ [mm] and the pitch (fundamental frequency $f$ [Hz]) is well approximated by Eq.~(\ref{eqn:calib}):
\begin{equation}
f = \frac{A}{L+e}
\label{eqn:calib}
\end{equation}
where $A$ is a constant that depends on the shape of the whistle, and $e$ is a correction length that absorbs the end effects of the tube.
A relation of this form is established knowledge in the acoustics of wind instruments~\cite{levine}.

\subsection{Code}
\label{sec:slot}

The code consists of pre-set candidate pitches (\emph{slots}).
Which slot a whistle sounds in makes one whistle correspond to one digit.
The implementation divides the range from G$\sharp$6 to G7 into semitone (100-cent) steps and uses 12 slots.
By choosing the equal-tempered semitone, which is common in music, an ordinary equal-tempered keyboard instrument such as a piano can be used directly as the lookup and decoding table when a person identifies the pitch by hand.

The method imposes on the code the constraint that adjacent whistles never sound the same pitch.
When several whistles are blown in succession, the change of pitch itself signals a boundary between data items, so both a person and the decoding program can detect the boundaries, and readout is efficient.
This constraint is a classical one~\cite{acousticbarcodes,goldman}.
Under the constraint, 11 slots, all different from the preceding one, can be chosen for the next whistle, so the data is represented as a sequence of base-11 digits from 0 to 10.
In this paper we call one such digit a \emph{symbol}.
A sequence of symbols is converted into a sequence of whistles by a differential rule: the next slot is the remainder of the preceding slot number plus one plus the symbol value, divided by 12.
With $q$ slots, the upper bound of the information that one whistle can record under this constraint is known to be $\log_2 (q-1)$ bits~\cite{shannon,immink}, and since the rule above uses all 11 choices for every whistle, it attains this bound regardless of the length of the sequence.
For error correction we use Reed--Solomon codes.
Because the number of symbols, 11, is prime, arithmetic over the finite field of order 11 can be implemented as it is, and one whistle corresponds to one computational symbol.
Since the codeword length is at most 10 symbols due to the constraint of the field order, a long symbol sequence is divided into several codewords, and parity symbols are appended to each (two symbols per codeword by default).

Taking the number of slots as 12 is also reasonable from the viewpoint of the amount of information recorded per unit volume.
Because the outer shape of the whistles is unified to match the longest tube used, widening the pitch range increases the volume of all whistles together, and the recorded information divided by volume takes its maximum near 10 semitones.
However, only three widths give a prime number of symbols, namely 7, 11, and 13 semitones, and the 11 semitones (12 slots) of this implementation is the densest among them (1.87\,bit/cm$^3$, only about 0.55\% below the maximum).

\subsection{Reference Whistle}
\label{sec:ref}

Because the pitch of a wind instrument is proportional to the speed of sound, a change of 10 degrees in air temperature shifts all whistles in the same direction by the same ratio (about 1.7\%, roughly three tenths of a semitone).
We therefore include one \emph{reference whistle} of known pitch, so that the pitches of the other whistles can be evaluated as ratios to the reference whistle.

\subsection{Readout by Electronic Devices and Readout by Hand}
\label{sec:paths}

The core of the method is that the same object can be read out both by an electronic device and by hand.
In readout by an electronic device, a web application that performs frequency analysis of the microphone input decodes the secret.
It works without a network connection, and error correction functions.
In readout by hand, one blows the reference whistle and looks for the tone of the same pitch, and for each data whistle counts how many steps it is away from the reference whistle.
The counterpart for comparison may be an equal-tempered keyboard instrument or the printed comparison plate (rightmost in the bottom row of Fig.~\ref{fig:carriers}).
When the comparison plate is used, one data whistle and one comparison whistle are blown at the same time to listen for beats.
Because the required operation is not the estimation of an interval but the judgment of sameness of pitch, it can be made in the form that beats are heard if the two tones differ and vanish if they match.
The resulting sequence of numbers requires the inverse transform back to the sequence of symbols: for each whistle, subtract the value of the preceding tone, subtract one more, and take the remainder on division by the number of slots.
This is one subtraction and one division each.
With the comparison plate, no electronic device appears anywhere, and readout is completed with 3D-printed objects alone.

What readout by hand is responsible for is reading the sequence of symbols.
The handling beyond that point is discussed in Sect.~\ref{sec:handscope}.

\subsection{Recordable Amount and Example Usage Scenarios}
\label{sec:profile}

With 12 slots and adjacent repetition forbidden, one whistle records $\log_2 11 \approx 3.46$ bits.
The number of whistles can be chosen according to the application.
A PIN or a passphrase of 20 bits is recorded with 8 whistles (1 parity symbol), a secret of a few bytes with about 20 whistles (2 parity symbols), and 128 bits of recovery information as used for cryptocurrencies with 49 whistles (10 parity symbols).
These counts include one reference whistle.

\subsection{Combination with Secret Sharing}
\label{sec:sss}

When the secret itself is to be protected, its protection is left to the mathematical properties of secret sharing~\cite{shamir}.
Secret sharing is a cryptographic technique that divides a secret into multiple shares such that the secret can be reconstructed only when a predetermined number of shares or more are gathered, and cannot be reconstructed from fewer.
In Shamir's secret sharing, reconstruction requires both the \emph{value} of each share and its \emph{index}, which indicates which share it is.
The industry standard SLIP-39~\cite{slip39} is a specification that encodes, in addition to the value and the index, management information such as the threshold and an identifier, and a checksum, into the share itself, so that for a 128-bit secret one share becomes 200 bits (75 whistles).
Moreover, encryption with a Feistel network before splitting makes a computer indispensable for decoding.
In this study we therefore decided to record only the value in a share.
The index is left to the object itself, and error detection to the parity of Sect.~\ref{sec:slot}.
Since the value of a Shamir share has the same number of symbols as the secret, a share thus becomes the same size as the secret.
In the 2-of-3 example of Sect.~\ref{sec:objects} (a split in which any two of three shares suffice for reconstruction; we use this notation hereafter), the difference in form among a box, a card, and a bookend serves as the index as it is, so there is no confusion about which object holds which share.
Paper shares look identical to one another, so the index must be included in the code, whereas everyday objects are diverse in appearance.
This is something that becomes possible precisely because the storage medium is physical.

\subsection{Released Artifacts}
\label{sec:artifacts}

We have released the CAD data and calibration data of the whistle, a toolkit for embedding into everyday objects, a decoder that runs in a browser alone, a cryptocurrency wallet that derives a key and an account address from the reconstructed secret and performs balance checks and transfers, reference implementations in Python and JavaScript with test vectors, lookup tables for performing error correction on paper, and example objects%
\ifanon\footnote{The URL is withheld for double-blind review.}%
\else\footnote{\url{https://github.com/qurihara/cipherflute}}%
\fi.
The toolkit for embedding into everyday objects is distributed in two forms: helper programs and a procedure document (a \emph{skill}) to be given to an agent based on a large language model (hereafter, LLM).
It describes, among other things, carving a space out of the host model as the convex hull of the whistles and opening the windows and mouthpieces of the whistles, so that the user can embed CipherFlute into an everyday object interactively with a prompt such as ``Using the CipherFlute skill, embed whistles whose secret is XXX into this CAD model.''

\section{Measurement and Validation}
\label{sec:impl}

\subsection{Determining the Fabrication Parameters of the Whistle}
\label{sec:calib}

A plate carrying 36 whistles in total, three for each of the 12 notes from G$\sharp$6 to G7, was printed and evaluated by blowing through all of them three times.
The variation when the same whistle was blown repeatedly was 15.2 cents, and the spread among the three whistles of the same note was 11.0 cents, so the variation attributable to fabrication itself is at most about 11 cents.
Refitting Eq.~(\ref{eqn:calib}) with the cavity lengths measured from the fabrication data gave a root-mean-square residual of 11.3 cents ($A = 87985.1$, $e = -10.010$).
All of these variations are sufficiently small relative to the 100-cent step.

\subsection{Can the Secret Be Read Out When the Temperature Changes?}
\label{sec:temp}

Five whistles were blown six times each in two environments, at 25.2\,$^\circ$C and 41.0\,$^\circ$C, and compared by the median.
In absolute terms, the reference note C7 rose by about 39 cents, but in the ratio to the reference whistle the residuals of all whistles stayed within $\pm 24$ cents even with a temperature difference of nearly 16 degrees, well inside the semitone boundary ($\pm 50$ cents), which confirmed by measurement that the self-correction works.

\subsection{Freedom in Print Orientation}
\label{sec:orient}

Taking the orientation in which the window of the whistle faces straight up as 0 degrees, we compared fabrication and sound production while rotating the whistle about its long axis with the whistle kept lying flat.
At 0, $\pm 45$, $\pm 90$, and $\pm 135$ degrees the whistle sounded in every case, whereas at 180 degrees (window facing straight down) the ceiling of the tube and the window were malformed and the whistle did not sound properly.
From this we defined the range of angles usable for embedding whistles as the continuous range from $-135$ to $+135$ degrees, which corresponds to 270 of 360 degrees.
Placing the long axis of the whistle vertically is not recommended at present, because printing with the mouthpiece facing up blocked the windway and the whistle did not sound, and printing with the mouthpiece facing down produced cases in which it did not sound properly.

\begin{figure}[tb]
\centering
\includegraphics[height=19mm]{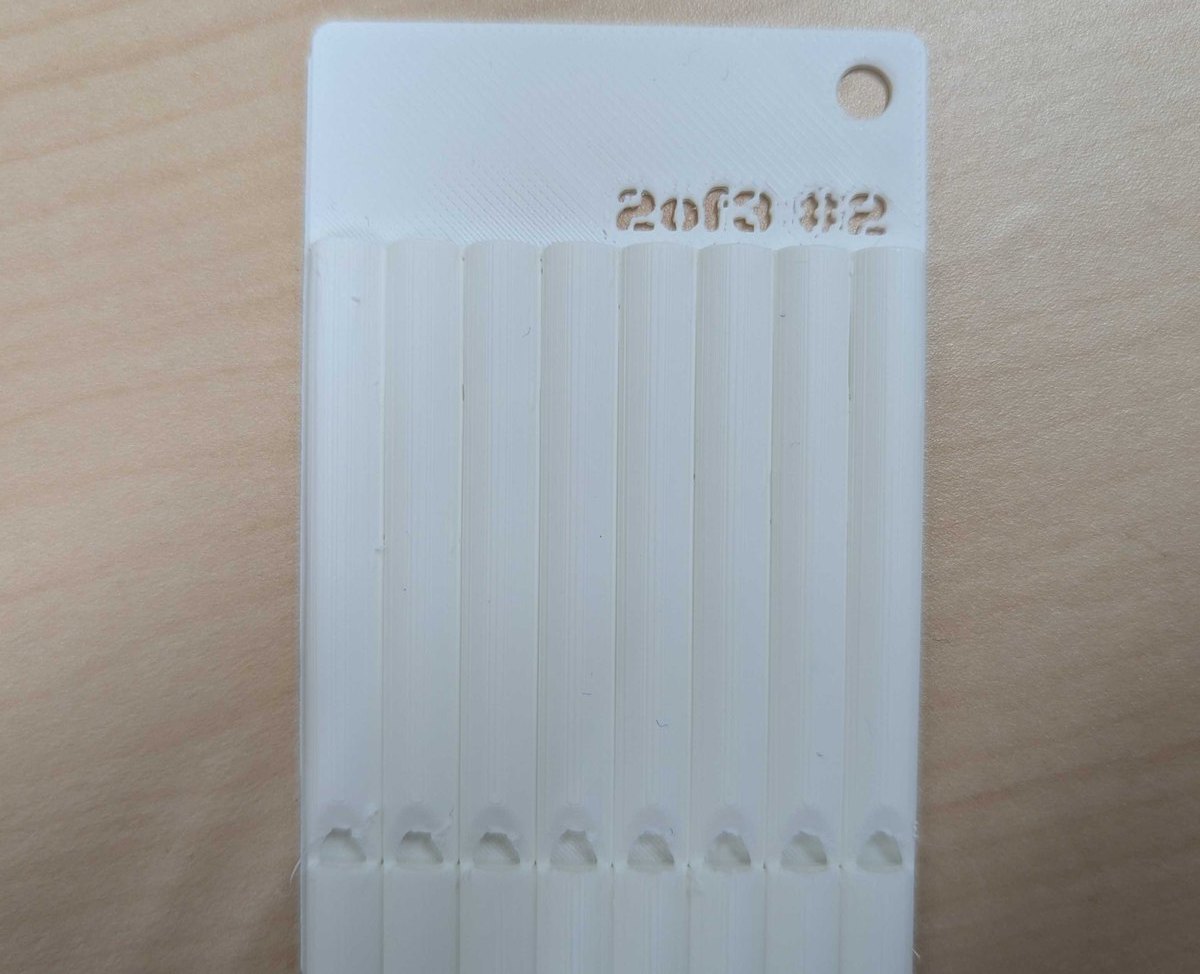}\hspace{1.5mm}%
\includegraphics[height=19mm]{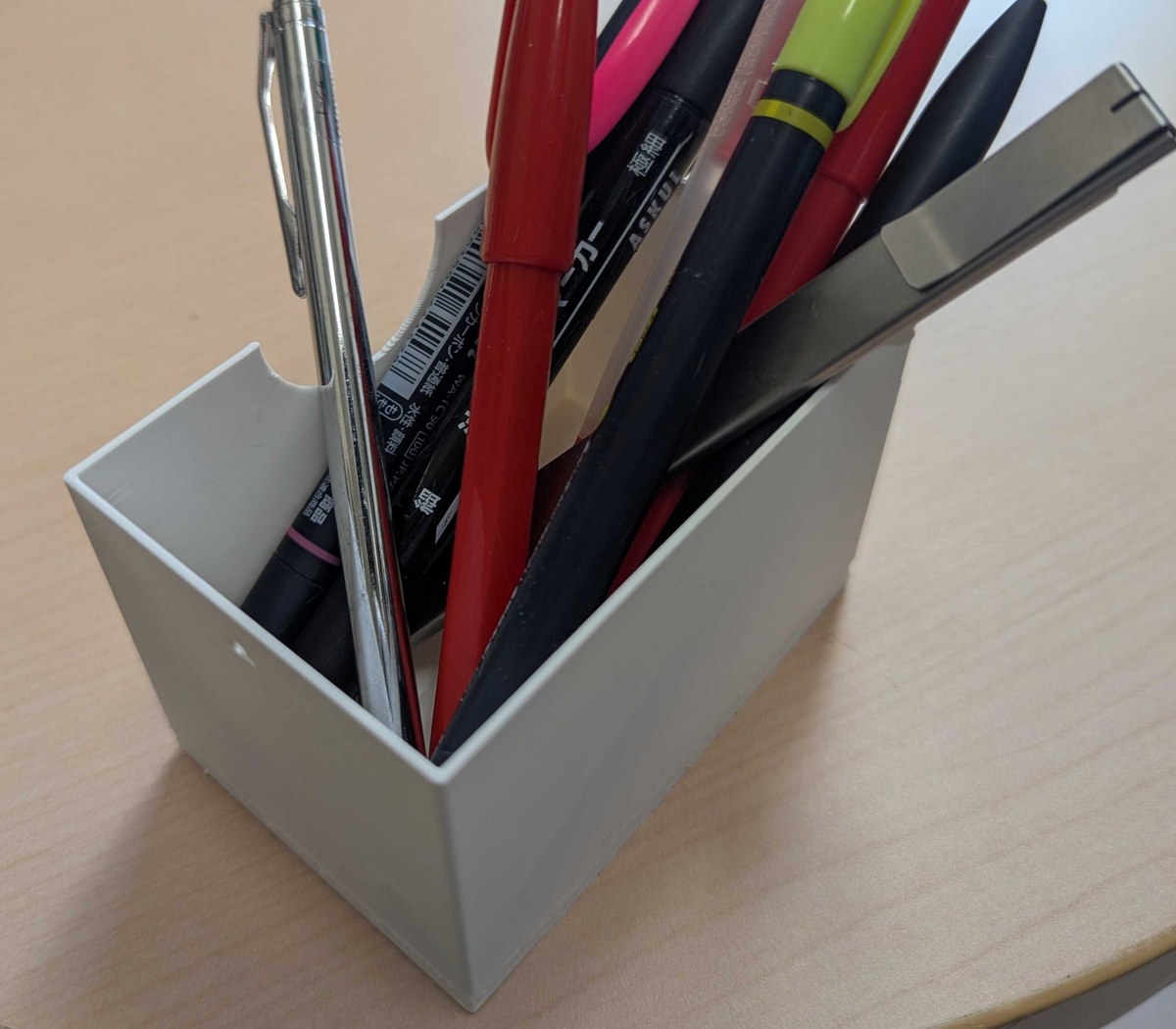}\hspace{1.5mm}%
\includegraphics[height=19mm]{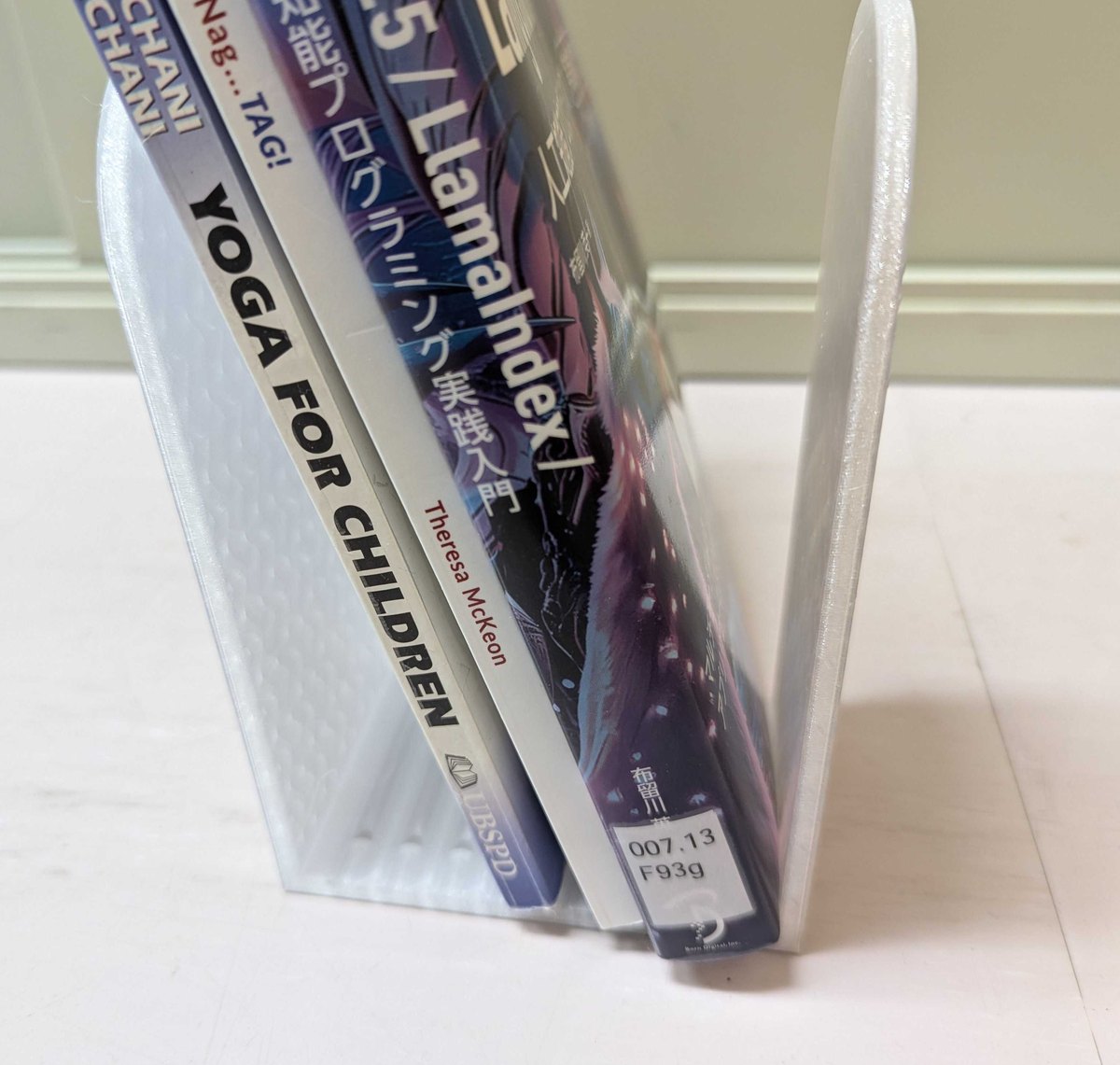}\hspace{1.5mm}%
\includegraphics[height=19mm]{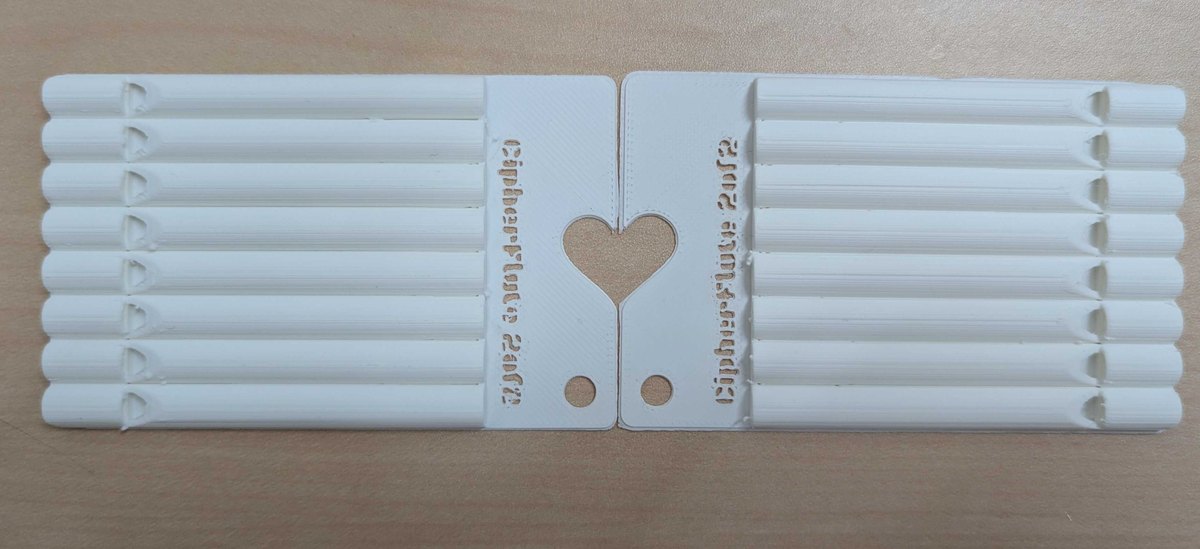}\\[1.5mm]
\includegraphics[height=19mm]{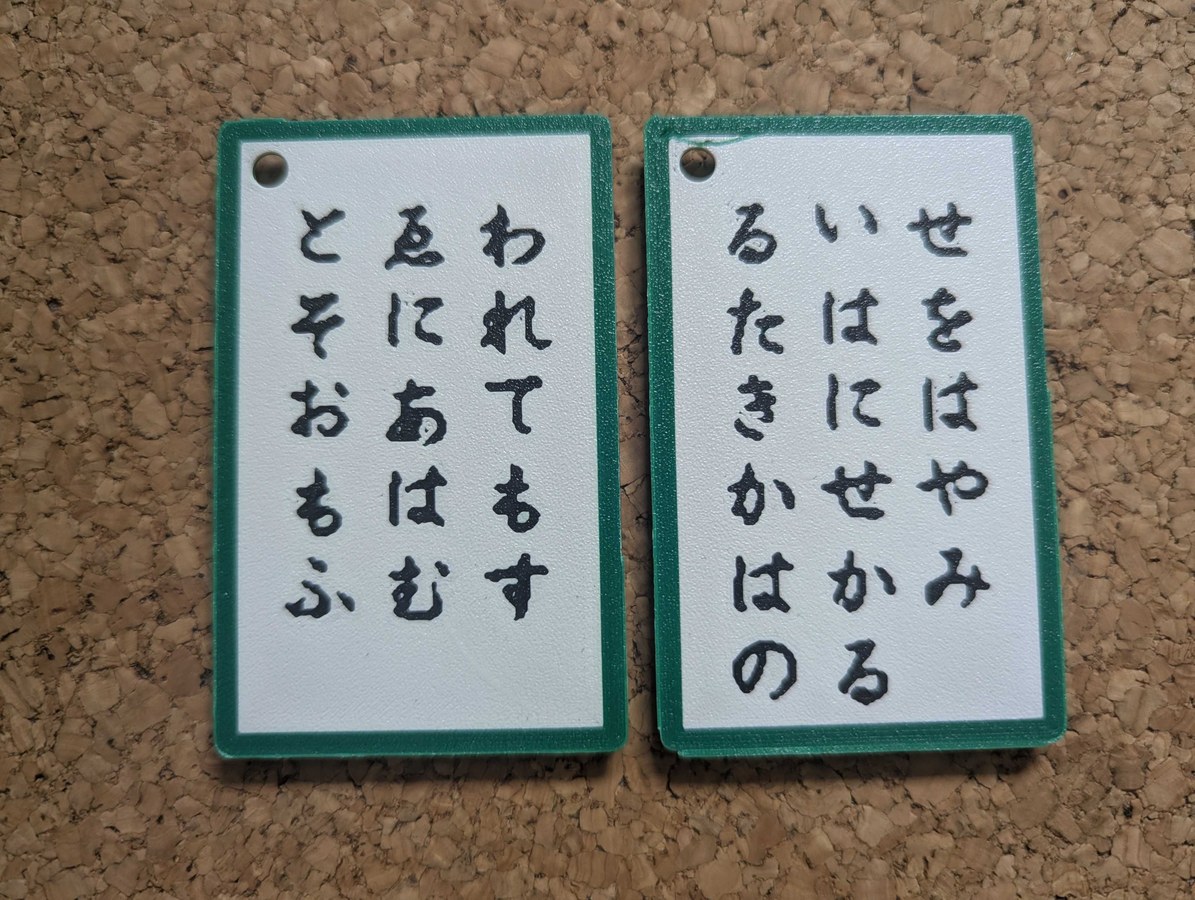}\hspace{1.5mm}%
\includegraphics[height=19mm]{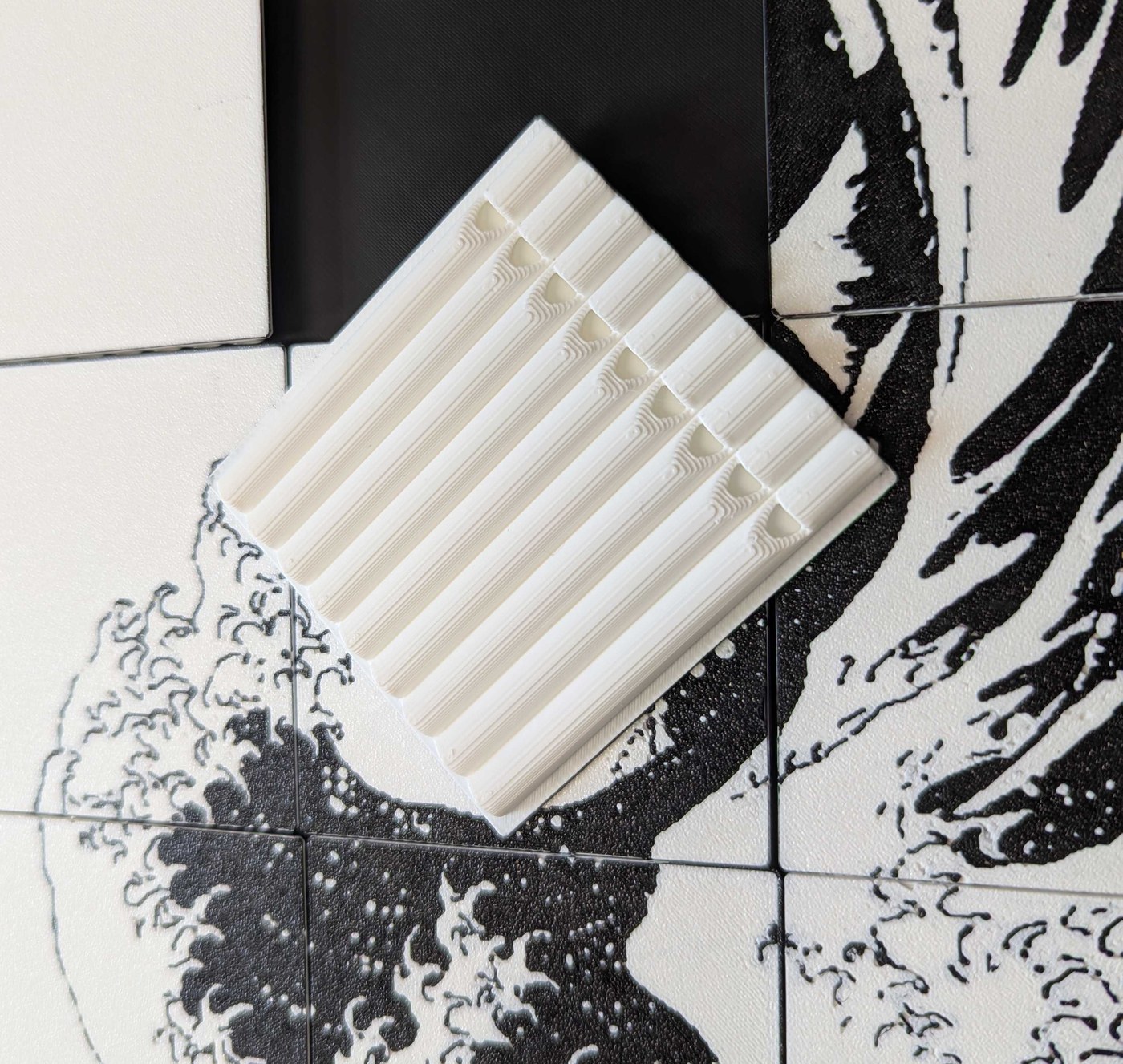}\hspace{1.5mm}%
\includegraphics[height=19mm]{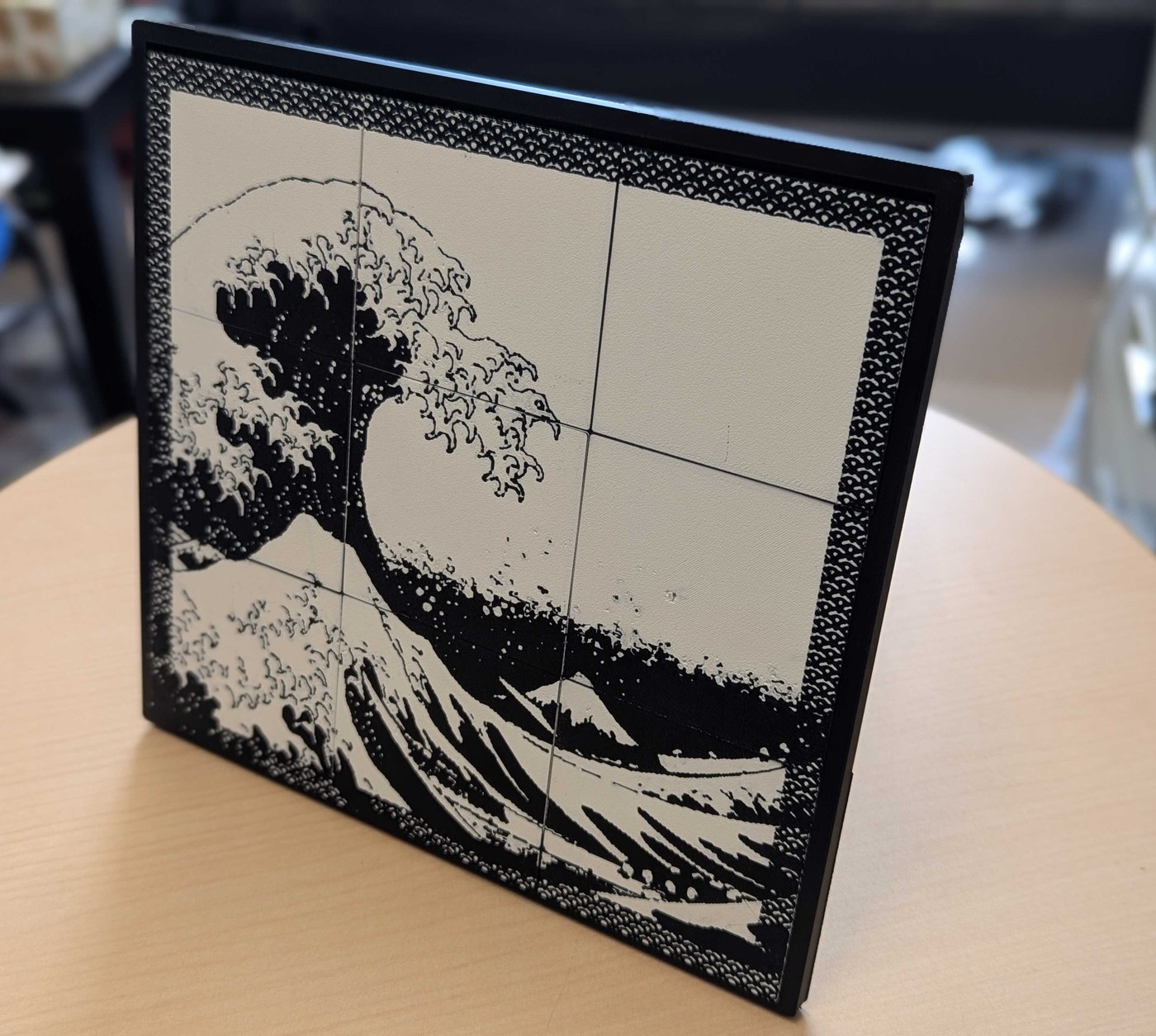}\hspace{1.5mm}%
\includegraphics[height=19mm]{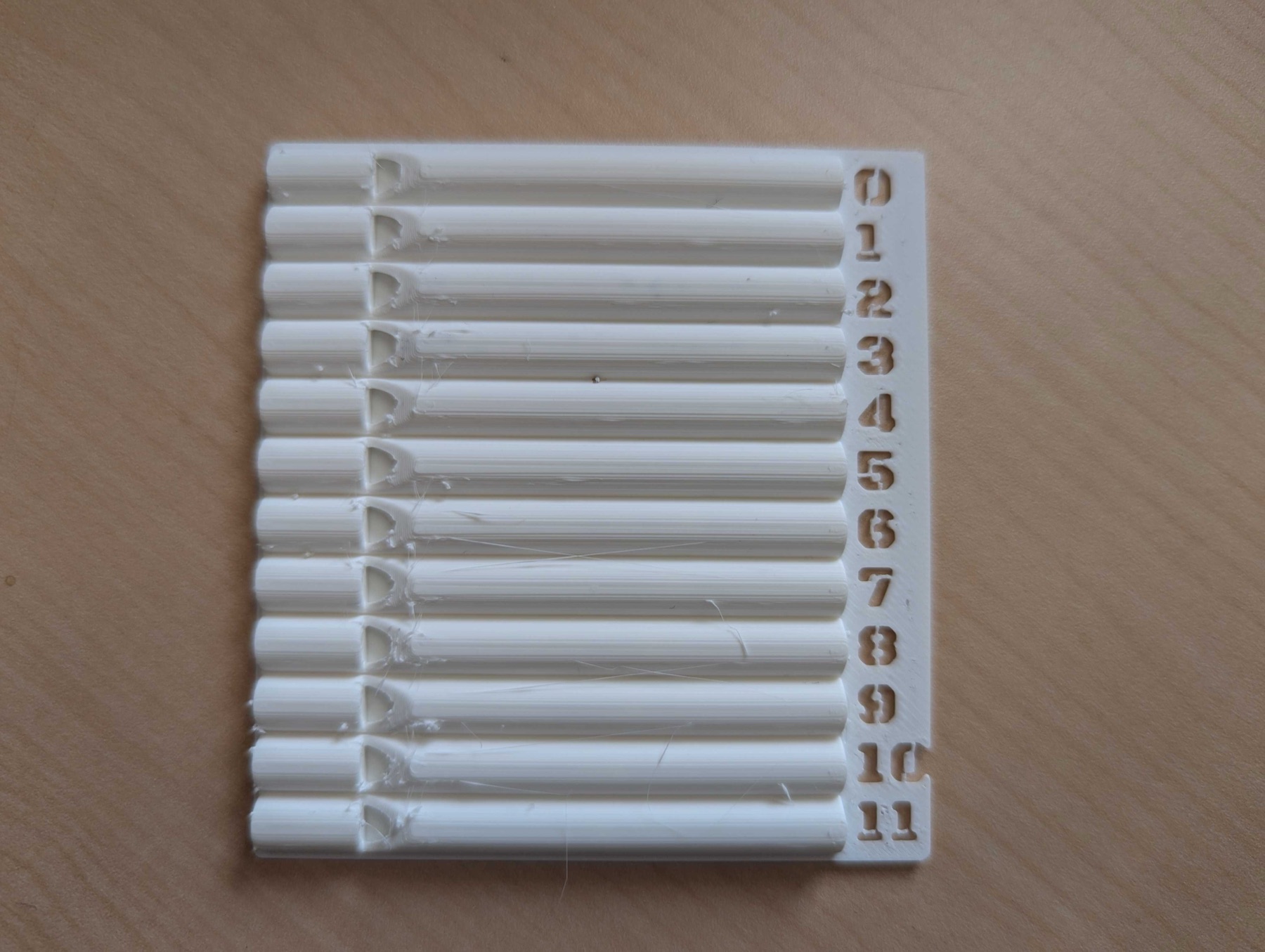}
\caption{Implemented storage media. (Top row, left three) A card, a box, and a bookend share a 2-of-3 secret. (Top row, rightmost) Cards on which a heart appears only when the two are put together. (Bottom row, leftmost) A pair of \emph{karuta}-card key holders; a classical poem is split into its first and second halves, and the poem is complete only when the two are together. (Bottom row, middle two) Image tiles; turned over, nine whistles are lined up on each, 81 in total on nine tiles. (Bottom row, rightmost) The comparison plate, with the slot numbers engraved on the plate. It is blown together with a data whistle.}
\label{fig:carriers}
\end{figure}

\subsection{Examples of Embedding into Everyday Objects}
\label{sec:objects}

This section presents examples in which secrets were actually embedded into everyday objects using the LLM skill described in Sect.~\ref{sec:artifacts}.
In every example, only textual instructions were given at the time of creation, and no manual CAD editing was performed.
The LLM used was Claude Opus 4.8, and the objects were printed in PLA and PETG on a Bambu Lab H2D.

The \emph{card} fuses eight whistles into a credit-card-sized plate ($85.6 \times 54 \times 4$\,mm) and records 20.8 bits.
It was designed with a size that fits in a wallet in mind.
The \emph{spool} arranges 49 whistles (including the reference whistle and 10 parity whistles) radially on the two flanges of a 3D-printer filament spool and records 128 bits, the size commonly used for cryptocurrency passphrases.

In the \emph{2-of-3} example, the secret was divided into three shares and stored in three everyday objects of different forms: a box (pen holder), a card, and a bookend (Fig.~\ref{fig:carriers}).
Whichever two are chosen, the secret can be reconstructed.
All three are arranged with eight whistles (one reference, five symbols, two parity), and one share records about 17.3 bits.
Because two parity symbols are appended, the share can be reconstructed from that medium alone even if one whistle in the middle fails to sound.

The \emph{pair heart cards} are two whistle cards with a heart shape at their boundary, holding a secret split 2-of-2.
Only when the two cards are put together and the whistles are blown is the secret reconstructed, and a destination page that was encrypted with the combined secret is displayed.

The \emph{pair key holders} are two cards modeled on the reading cards of \emph{karuta}, a Japanese card game, with whistles arranged on the back ($54 \times 85.6 \times 4.8$\,mm, eight whistles).
A classical poem by Sutoku-in was printed split into its first and second halves (Fig.~\ref{fig:carriers}).
Whereas the heart cards express the pairing graphically, these express it semantically.

The \emph{image tiles} divide a picture into a grid and place whistles on the back of each tile (Fig.~\ref{fig:carriers}).
In this example, Katsushika Hokusai's \emph{The Great Wave off Kanagawa} was divided into nine tiles in three columns and three rows (each $68.0 \times 64.6 \times 4.78$\,mm).
Turning them over and blowing reconstructs the secret.
Likewise, given any picture, a complete set is generated.
Whereas the preceding examples each show one configuration with one object, with the image tiles the number of tiles and the assignment of symbols to whistles can be chosen independently afterwards.
We have confirmed that by blowing the nine tiles in order, the 186.8 bits held by 81 whistles (9 reference, 54 symbol, and 18 parity whistles) can be decoded as a single secret.
With the same construction, if all nine tiles form one symbol sequence, the 72 whistles other than the reference whistles (about 249 bits) can be devoted to one secret, and if some whistles are made dummies, diverse combinations of secret sharing can be realized while the appearance remains that of nine tiles.
Among the implementations in this paper, the image tiles have the highest information density.

For every one of the everyday objects above, blowing the appropriate combination succeeded in decoding on a smartphone and in logging in to the cryptocurrency wallet.

\section{Discussion and Limitations}
\label{sec:disc}

\subsection{The Scope of ``No Electronic Device Required''}
\label{sec:handscope}

This study proposes a way of recording secrets that can be decoded without special equipment.
When no computer is used for decoding, the step from the sequence of tones to the sequence of symbols can be performed completely with a keyboard instrument or the comparison plate alone, but beyond that point the path branches according to the application.

In applications without parity symbols, the sequence of symbols read is the secret itself.
If the note names written down are treated as the secret, neither a lookup table nor calculation is needed.
The range is the 12 semitones from G$\sharp$6 to G7, in which each of the 12 note names appears exactly once, so no octave discrimination is necessary and the sequence of note names heard corresponds directly to the secret.

The only operation required for comparison is the judgment of sameness of pitch, which presupposes no training, although we have not confirmed this with untrained users (Sect.~\ref{sec:future}).

When parity symbols are appended, error correction requires calculation.
However, with a table of the 10 powers and a table of logarithms, error correction can be performed on paper with calculations at the level of the four arithmetic operations.
Being able to choose between the electronic path and the human path according to the application is a feature of the proposed method.

\subsection{What the Method Protects, and What It Does Not}
\label{sec:scope}

Since the proposed method publishes the encoding and decoding scheme itself, the secret is only its value.
Furthermore, the only technical mechanism implemented for protecting the secret is the use of secret sharing.
Neither the object itself nor the disguise as an everyday object has any power of concealment.
There are four things that can be claimed about the security of the method: first, the threshold for readout is low; second, it increases the search effort of an intruder who does not know the scheme; third, because the object has no electronic components, there is no attack path that exploits vulnerabilities in firmware or software, and because it can be self-made no trust in a manufacturer~\cite{casascius} is needed; and fourth, legitimate readout is accompanied by sound and can be performed in front of a witness.

On the other hand, there are also things that cannot be claimed.
First, reading by an attacker who has identified the storage location cannot be prevented.
Since the tube length is a static shape, it can be read without blowing by using transmission imaging or computed tomography.
That the inner diameter of a tube can be recovered from computed tomography has been demonstrated by research that reconstructs a three-dimensional model of a \emph{shakuhachi} flute~\cite{nakao}.
Second, copying and tampering cannot be detected.
Because the whistles can be read any number of times without damage, no trace remains when they are copied, and the owner cannot notice a leak.
As shown by research that recovers the bitting of a physical key from a photograph~\cite{laxton} and research that duplicates restricted keys with a 3D printer~\cite{burgess}, an observable physical token should be assumed to be copyable.
Third, the sound emitted during decoding cannot be concealed.
It has already been shown that no confidentiality can be expected from the acoustic channel~\cite{halevi}, and we take the same position as work that redesigned the acoustic channel as a public channel guaranteeing integrity only~\cite{aic}.
Fourth, the effect of disguise as an everyday object has an upper limit.
Measurements have shown that physical protection can be defeated in a short time and at low cost~\cite{johnston,appel}, and what can be expected of disguise as an everyday object is likewise limited to increasing the effort of a searcher who does not know the scheme~\cite{wolfe,crawford}.

Finally, there is an operational caveat.
Because the print data contains the secret as it is, slicing and printing should be performed disconnected from the network.
However, since attacks that recover the shape from the operating sound or magnetic field of a 3D printer exist~\cite{chhetri,jamarani,toolofspies}, disconnection alone is insufficient, and verification of the authenticity of the slicer and the firmware should be included in the operation.

\subsection{Limitations}
\label{sec:limits}

The method falls below optical codes in information density per area and in readout speed (Sect.~\ref{sec:related}).
A 128-bit secret fits in a small area with a specification that uses a two-dimensional code and can be read with a single camera capture, whereas our method requires 49 whistles and readout also takes time.

There is also an issue of inclusion regarding hearing.
Because readout by hand uses hearing, people with hearing impairments cannot use it.
Since readout by an electronic device coexists, this is not exclusion, but not everyone can enjoy the advantage of readout that requires no equipment.

\subsection{Future Work}
\label{sec:future}

The first item is to exploit the simultaneous sounding of multiple whistles.
In the current scheme of blowing whistles one at a time, the sound of a whistle varies to some extent with differences in breath strength.
If a mechanism that sounds multiple whistles simultaneously is adopted, they share the same breath, so the variation due to breath also becomes common to them.
Improvements in information density and further ease of decoding by hand may also become possible.
The second item is improving covertness with whistles at inaudible frequencies, like a ``dog whistle.''
We will also work on evaluating readout by untrained users, on changes over time, and on quantifying the effect of disguise as an everyday object.

\section{Conclusion}
\label{sec:concl}

We proposed CipherFlute, a method that encodes a secret into the tube lengths of multiple 3D-printed whistles and reads it out from the pitches produced by blowing them.
Its distinctive feature is that no special equipment is required for readout.
Because the pitches used for the code are spaced in semitones, an equal-tempered keyboard instrument serves directly as a lookup table, the only operation required is the judgment of sameness of pitch, and with a comparison plate prepared, readout is completed with 3D-printed objects alone.
Although it is a passive acoustic storage medium, it can read out a value unknown to the reader side.
Because the code is expressed as shape, the material and color of the medium are free, and because the orientations printable without support material span 270 degrees, it can be embedded in diverse everyday objects.
In addition to the CAD data of the whistle and the implementation of the code, we released a toolkit including a skill for LLMs and presented examples embedded in diverse everyday objects with textual instructions alone.
For every one of these objects, decoding and login to the cryptocurrency wallet succeeded, and we validated encoding and decoding of up to 186.8 bits.

\label{bodyend}
\ifanon\else
\begin{credits}
\subsubsection{\ackname}
We thank Yuko Fujita for her cooperation in prototyping the everyday objects.
\end{credits}
\fi

\bibliographystyle{splncs04}
\bibliography{cipherflute_en}

\end{document}